# Convergence and utilitarian properties of analytical series for neutron Thermal Scattering Law

[1]R S Keshavamurthy and [2]Mala N Rao

[1]Ramaiah University of Applied Sciences, Bengaluru 560054, India

[2]Solid State Physics Division

Bhabha Atomic Research Centre Mumbai 400085, India &

Homi Bhabha National Institute, Anushaktinagar, Mumbai 400094, India

*Corresponding author: mala@barc.gov.in*

## Abstract

Rational approximations for Phonon Density of States (PDOS) have recently been successfully deployed in converting phonon expansion series for neutron Thermal Scattering Law (TSL) into an analytic series of simple arithmetic terms for TSL. The convergence and utilitarian properties of the terms of series is investigated in this paper. For the first time we have obtained simple analytic forms for the remainder term for phonon expansion series which hold generically for any material whose PDOS can be expressed in the rational forms proposed by us. Relative error bounds reflecting the accuracy of truncated series are worked out for examples of Be and graphite from ENDF-B-VII and also from ENDF-B-VIII.0 which have substantially different shapes of PDOS. To understand and enhance the utilitarian aspects, we have computed up to 20 terms of the series and showed that more restrictive relative error bounds are obtained when sequence of higher order terms start decreasing. Our phenomenological study of momentum transfer($\alpha$) independent parts of higher order terms show that they decrease exponentially and hence amenable to easy extrapolations obviating the need for time intensive computation of terms of very high order.

*Keywords*: Phonon expansion series, rational approximations, analytic series, Remainder term, Behavior of momentum independent parts of terms

# 1. Introduction

At low neutron energies, movement of atoms in materials impacts neutron thermal scattering data (Van Hove, 1954). The influence of these chemical binding effects on the scattering of neutrons is expressed by the Thermal Scattering Law (TSL), $\mathcal{S}(\alpha,\beta)$. Inelastic part of the scattering is crucial for spectral changes, resonance absorption and temperature coefficients. For neutron transport calculations (e.g., Monte Carlo), TSLs are tabulated in Evaluated Nuclear Data Files (ENDF) and recorded in the ENDF/B database for a suite of materials. Phonon Density of States (PDOS) is an important input for evaluation of TSL and requires theoretical models or good experimental data for its determination. Inelastic scattering consists of incoherent and coherent parts. Incoherent part is the most important part in reactor context and is the default option in codes like LEAPR (Conlin et.al., 2021) and (Xu and Noguere, 2022) though coherent part is shown to be important in low momentum transfer region(Tang et.al., 2021), (Al-Qasir et.al., 2021),(Fleming et.al.,2023). Incoherent term is computed by the Phonon Expansion Method (PEM) in standard codes like NJOY (Muir et.al, 2019) and CINEL (Xu and Noguere, 2022). The PEM generates TSL as a sum of integral convolutions of the phonon spectrum for a user defined $\beta$ grid and maximum phonon order, indicative of numerical convergence of the series. Though the convergence of the standard Phonon Expansion series is not in doubt, there has been no systematic study of remainder term representing the contribution of high-order phonon processes. Also, choice of $\beta$ grid values poses some problems in numerical computations (Trainer, Forget and Conlin 2020) of phonon expansion series. Another method which has shown potential is to compute the inelastic contribution to the TSL using fast Fourier Transforms (FFTs) (Wormald et.al, 2024). This method does away with Phonon expansion. The method is in early stages. In our recent studies (Keshavamurthy et.al., 2024), (Keshavamurthy, Iyengar and Rao, 2025), We have shown that phonon expansion series can be converted into an analytical series for TSL if one uses rational approximations to represent Phonon Density of States. The series terms do not need numerical integration and have simple analytic forms expressed as a sum of asymmetric resonance shapes. Choosing Phonon Density of States (PDOS) for Be metal and Graphite from ENDF-B-VII (MacFarlane et.al, 2016), our studies have shown that with terms as few as 8, the analytic series can be fast and reproduce trends of TSL in important regions of momentum and energy transfers. But the question of how many terms are required to achieve a specified accuracy for any (momentum transfer ($\alpha$), energy transfer ($\beta$)) pair is important. This naturally brings us to the general study of convergence and functional properties of the terms of the analytic series. Section 2 discusses convergence properties of our analytical series and to obtain a general analytic expression for the remainder term irrespective of material for any ($\alpha$, $\beta$) value. We also obtain a more restrictive remainder expression which depends on material and momentum transfer and demonstrate its usefulness by four examples of PDOS of Be metal and Graphite corresponding to ENDF-B-VII and ENDF-B-VIII.0 data. The PDOS for each material have dissimilar shapes. Section 3 presents the systematics of behavior shown by momentum independent part of the terms for all the four cases computed up to 20 terms and discuss how shown behaviors are amenable to easy extrapolations obviating the need for time intensive computations of terms of high order and enhancing the practical utility in fast calculations of TSL. In the last Section 4, we present our conclusions

## 2.0 Analytical series for neutron Thermal Scattering Law (TSL) and its convergent properties

### *2.1. The Series for TSL*

For the sake of continuity, we briefly give the notations and the results obtained in our earlier paper (Keshavamurthy et.al, 2024). In the incoherent Gaussian approximation, the neutron TSL is given by (MacFarlane, 1994)

$$\mathcal{S}(\propto, \beta) = \frac{1}{2\pi} \int_{-\infty}^{\infty} e^{i\beta t} e^{-\gamma(t)} \, \mathrm{dt}, \tag{1}$$

where

$$\gamma(t) = \alpha \int_{-\infty}^{\infty} \frac{\rho(\beta')\left(1-e^{-i\beta' t}\right)e^{-\beta'/2}}{2\beta' \sinh\left(\frac{\beta'}{2}\right)} \mathrm{d}\beta' \quad . \tag{2}$$

$$\text{Here } \propto = \frac{E+E'-2\mu\sqrt{EE'}}{A\,kT} \; , \beta = \frac{E'-E}{kT} \; . \tag{3}$$

$E$ and $E'$ represent incident and scattered energies and $\mu$, the cosine of the scattering angle. Momentum and energy transfers are expressed through dimensionless parameters $\alpha$ and $\beta$. Phonon Density of States (PDOS) is denoted by $\rho(\beta')$. We proposed rational approximations for PDOS in the following form

$$\rho(\beta) = \sum_i \frac{P_i \beta^2}{\beta^2 + \Delta_i \left(\beta^2 - \beta_i^2\right)^2} \tag{4}$$

where $P_i$ are the peak parameters, $\beta_i$ are the approximate values of $\beta$ where peaks are observed and $\Delta_i$ are parameters indicative of the widths of the peaks. Using another rational form proposed by us for $\frac{\beta'}{e^{\beta'}-1}$,

$$\frac{\beta'}{e^{\beta'}-1} = \frac{5-2.36\beta'+0.31\beta'^2}{4.934+0.001(\beta'-8.1)^2} \quad , \tag{5}$$

Integral $\gamma(t)$ was obtained in the form

$$\gamma(t) = \alpha\lambda - \alpha \int_{-\infty}^{\infty} e^{-i\beta' t} \frac{\left(5-2.36\beta'+0.31\beta'^2\right)}{(4.934+0.001\,(\beta'-8.1)^2)} \sum_i \frac{P_i}{\beta'^2+\Delta_i\left(\beta'^2-\beta_i^2\right)^2} \mathrm{d}\beta' \tag{6}$$

After some algebra, we obtained the expression for the symmetric TSL for the inelastic part,

$$SS(\propto,\beta) = e^{-\frac{\beta}{2}}\mathcal{S}(\alpha,-\beta) = e^{\frac{\beta}{2}}\mathcal{S}(\alpha,\beta) = \frac{e^{\beta/2}e^{-\propto\lambda}}{2\pi}\sum_{1}^{\infty} S(\propto,\beta,n) \tag{7}$$

with $S(\propto,\beta,n)$ given by

$$S(\propto,\beta,n) = \frac{\alpha^n}{n!} \int_{-\infty}^{\infty} dt\, e^{i\beta t}(A(t)^n\,\theta(-t)^n + B(t)^n\,\theta(t)^n) \tag{8}$$

where $A(t)$ and $B(t)$ have the form

$$A(t) = \sqrt{2\pi}\sum_{i=1}^{p}(a_i + ib_i)e^{(c_i + id_i)t} = \sqrt{2\pi}\sum_{i=1}^{p} R_i\, e^{i\theta_i}e^{(c_i + id_i)t} \tag{9}$$

$$B(t) = \sqrt{2\pi}\sum_{i=1}^{p}(a_i - ib_i)e^{(-c_i + id_i)t} = \sqrt{2\pi}\sum_{i=1}^{p} R_i\, e^{-i\theta_i}e^{(-c_i + id_i)t} \tag{10}$$

where coefficients $a_i$ and $b_i$ arise from taking Inverse Fourier Transform of (6). If the number of rational terms in (4) is $p_r$, then $p=2p_r+1$. The evaluation of the coefficients is done by using Wolfram-Alpha basic software (Wolfram, 2022) as described in our earlier paper (Keshavamurthy et.al, 2024), and

$$R_i = \sqrt{{a_i}^2 + {b_i}^2}\ ;\ \theta_i = tan^{-1}(\frac{b_i}{a_i}) \tag{11}$$

The integral in (8) was evaluated to get the expression

$$S(\alpha,\beta,n) = \frac{(2\pi)^{n/2}\alpha^n}{n!}\sum_{k_1=1,k_2=1\ldots k_n=1}^{p,p..p} 2\,R_{k_1}R_{k_2}..R_{k_n}\frac{(d_{nt}+\beta)\sin(\theta_{nt})+c_{nt}\cos(\theta_{nt})}{(d_{nt}+\beta)^2+{c_{nt}}^2} \tag{12}$$

Here $\theta_{nt}, d_{nt}\ and\ c_{nt}$ denote $(\theta_{k_1} + \theta_{k_2} + ..\theta_{k_n}), (d_{k_1} + d_{k_2} + ..d_{k_n})\ and\ (c_{k_1} + c_{k_2} + ..c_{k_n})$ respectively. Computations of the above can be carried out using Simple Multiplication Algorithm (SMA), by summing over all the indices $k_1, k_2 \ldots k_n$ up to $p$, the number of terms in the multinomial.

### *2.1.1 TSL series by application of Combinatorics*

For larger $p$ values (e.g., it is 17 for graphite) and higher $n$ values of the series, SMA can be time consuming. We developed in a following paper (Keshavamurthy, Iyengar and Rao, 2025) use of combinatorics for expansion of powers of multinomials which makes the computations with far higher efficiencies. Denoting

$$U_i = R_i \exp(i\theta_i)\exp(c_i\, t + id_i t); \tag{13}$$

$$V_i = R_i \exp(-i\theta_i) \exp(-c_i\, t + i d_i t); \tag{14}$$

and using multinomial theorem for $A(t)^n$

$$A(t)^n = (2\pi)^{n/2} \left(U_1 + U_2 + U_3 + \cdots + U_p\right)^n = (2\pi)^{n/2} \sum_{\lambda=1}^{n_P} \sum_{\tau=1}^{u_\lambda} C_\lambda\, P_{\lambda\tau} \tag{15}$$

where $n_P$ represents number of partitions, and

$$P_{\lambda\tau} = U_1^{\lambda_{\tau 1}} U_2^{\lambda_{\tau 2}} .. U_p^{\lambda_{\tau p}} \tag{16}$$

with

$$C_\lambda = \frac{n!}{\lambda_{\tau 1}! \lambda_{\tau 2}! \ldots \lambda_{\tau p}!} \tag{17}$$

This number is same for all unique permutations of the numbers in the partition $n_\lambda$. Similarly

$$B(t)^n = (2\pi)^{n/2} \sum_{\lambda=1}^{n_P} \sum_{\tau=1}^{u_\lambda} C_\lambda\, Q_{\lambda\tau} \tag{18}$$

with

$$Q_{\lambda\tau} = V_1^{\lambda_{\tau 1}} V_2^{\lambda_{\tau 2}} .. V_p^{\lambda_{\tau p}} \tag{19}$$

Using the above expressions, we showed that

$$S(\alpha, \beta, n) = (2\pi)^{n/2} \frac{\alpha^n}{n!} \sum_{N=1}^{T_n} X_N \frac{(\delta_N + \beta)\xi_N + \kappa_N \chi_N}{(\delta_N + \beta)^2 + {\kappa_N}^2} \tag{20}$$

where $T_n$ is the total number of unique permutations of all partitions of $n$ and is equal to $C(n+p-1,p-1)$ and

$$X_N = 2 R_1^{\lambda_{\tau 1}} R_2^{\lambda_{\tau 2}} .. R_p^{\lambda_{\tau p}}\, C_{\lambda N}\,, \;\; C_{\lambda N} = C_\lambda \;\; if\ N \in u_\lambda$$

$$\delta_N = \lambda_{\tau 1} d_{\tau 1} + \lambda_{\tau 2} d_{\tau 2} + .. \lambda_{\tau p} d_{\tau p}$$

$$\xi_N = \sin\left(\lambda_{\tau 1} \theta_1 + \lambda_{\tau 2} \theta_2 + .. \lambda_{\tau p} \theta_p\right) \tag{21}$$

$$\kappa_N = \lambda_{\tau 1} c_{\tau 1} + \lambda_{\tau 2} c_{\tau 2} + .. \lambda_{\tau p} c_{\tau p}$$

$$\chi_N = \cos(\lambda_{\tau 1} \theta_1 + \lambda_{\tau 2} \theta_2 + .. \lambda_{\tau p} \theta_p)$$

Use of (20) made the calculations much faster as it contains far fewer terms and involves no numerical integration. Enumeration of integer partitions and unique permutations have been carried in the present study using software of Igor Peretta (2025) and Jos(2025).

### *2.2 Additional Illustrative cases with more series terms*

Be metal and Graphite from ENDF-B-VII (MacFarlane et.al, 2016) were considered for rational fits in our earlier studies ( Keshavamurthy et.al., 2024), (Keshavamurthy, Iyengar and Rao 2025). We used 4 term and 8 term rational approximations for their Phonon Density of States and successfully reproduced trends of TSL by the analytic series. The number of terms were limited to 8. We have now considered 20 terms. As additional examples, we have considered PDOS of Be metal and Crystalline Graphite from ENDF-B-VIII.0. The PDOS are vastly different from the earlier shapes and it is actually the shapes of PDOS that determine the number of terms and the parameters in the fits.

The fits are shown in Figs.1a and 1b. Unlike the ENDF-B-VII data, we used 5-term fit for ENDF-B-VIII.0 for Be-metal. For crystalline graphite 8-term fit was used but with different values of parameters. The fit is a good representation of peaks. The parameters for the fits are given in Tables 1-2 and the Debye-Waller coefficients calculated are given in Table 3. The goodness of the fits can be seen through agreements to the extent of 16% in case of Be and 8 % in case of graphite.

**Table 1: Parameters used to represent Be PDOS from (ENDF-B-VIII.0)**

| Peak number | $\beta_i$ | $P_i$ | $\Delta_i$ |
| --- | --- | --- | --- |
| 1 | 1.4 | 1.5 | 1.0 |
| 2 | 2.13 | 26 | 3.6 |
| 3 | 2.512 | 8.017 | 90 |
| 4 | 2.79 | 18.4 | 2.5 |
| 5 | 3.204 | 22.022 | 70 |

**Table 2: Parameters used to represent crystalline Graphite PDOS (ENDF-B-VIII.0)**

| Peak number | $\beta_i$ | $P_i$ | $\Delta_i$ |
|---|---|---|---|
| 1 | 0.7 | 0.4 | 0.2 |
| 2 | 0.8 | 1.6 | 5.0 |
| 3 | 2.3 | 3.3 | 4.0 |
| 4 | 3.1 | 4.6 | 10.0 |
| 5 | 4.2 | 3.6 | 8.0 |
| 6 | 5.92 | 1.0 | 1.0 |
| 7 | 6.8 | 7.4 | 10.0 |
| 8 | 7.8 | 6.9 | 12.0 |

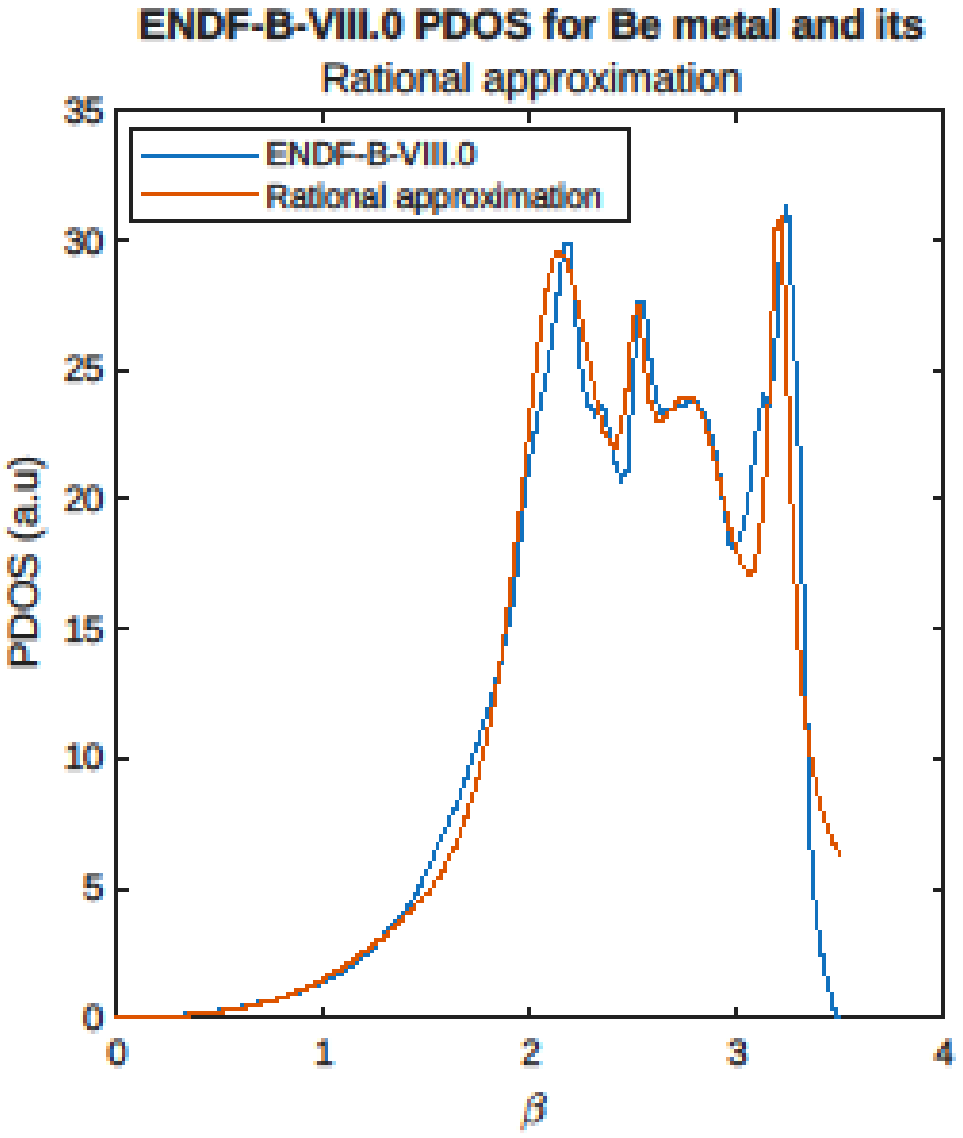

Fig.1a

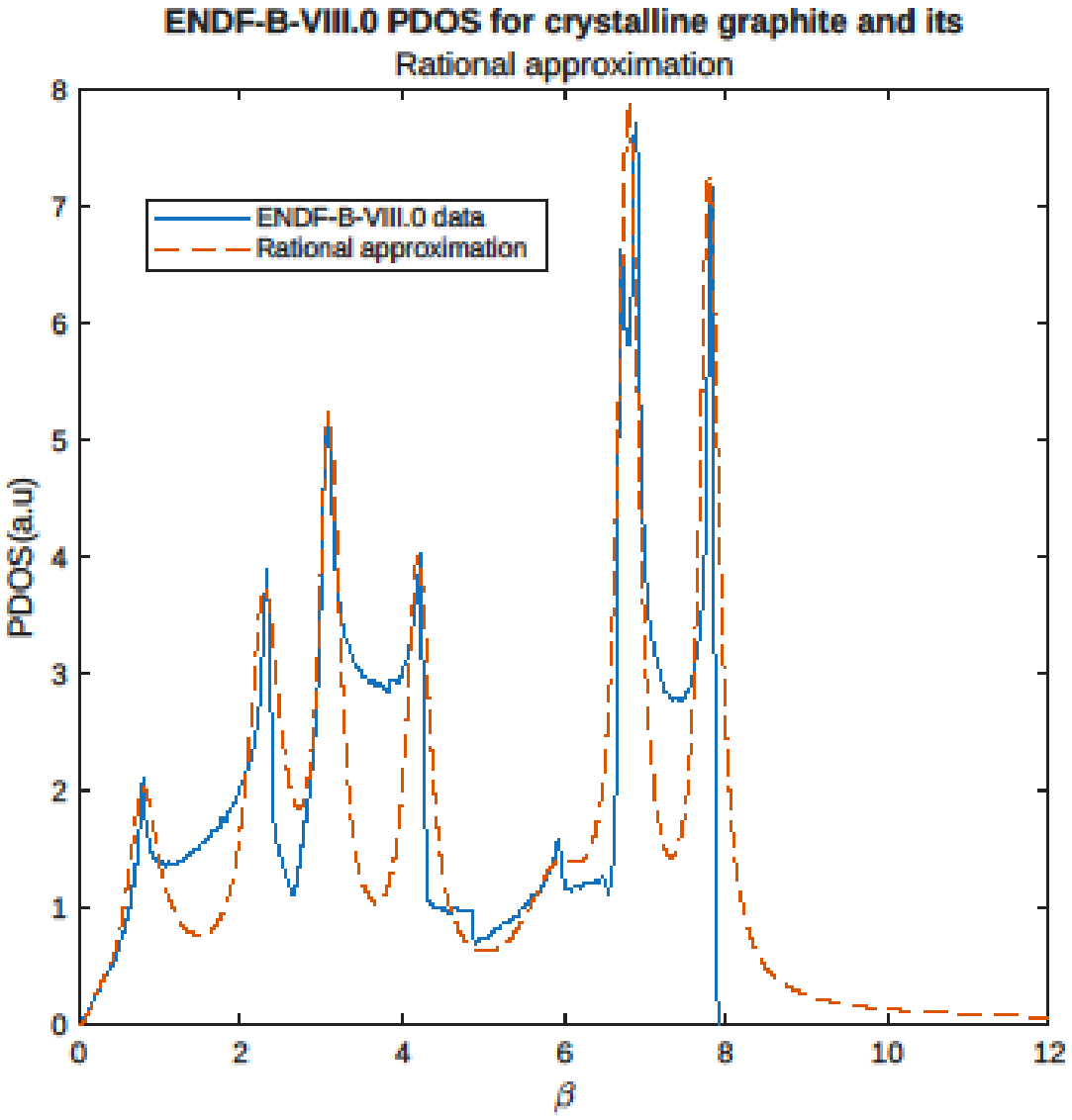

Fig.1b

**Fig.1. Our rational fits to Phonon Density of States data from ENDF-B-VIII.0 for Be-metal and crystalline graphite**

**Table 3: Comparison of Debye-Waller coefficients**

| Temperature(K) | Material | Debye-Waller Coefficient/eV (Calculated from rational approximation of PDOS from ENDF-B-VIII.0) | Debye-Waller Coefficient/eV (Numerical Calculation directly from ENDF-B-VIII.0) |
|---|---|---|---|
| 296 | Be | 19.51 | 23.24 |
| 296 | Crystalline Graphite | 29.78 | 32.35 |

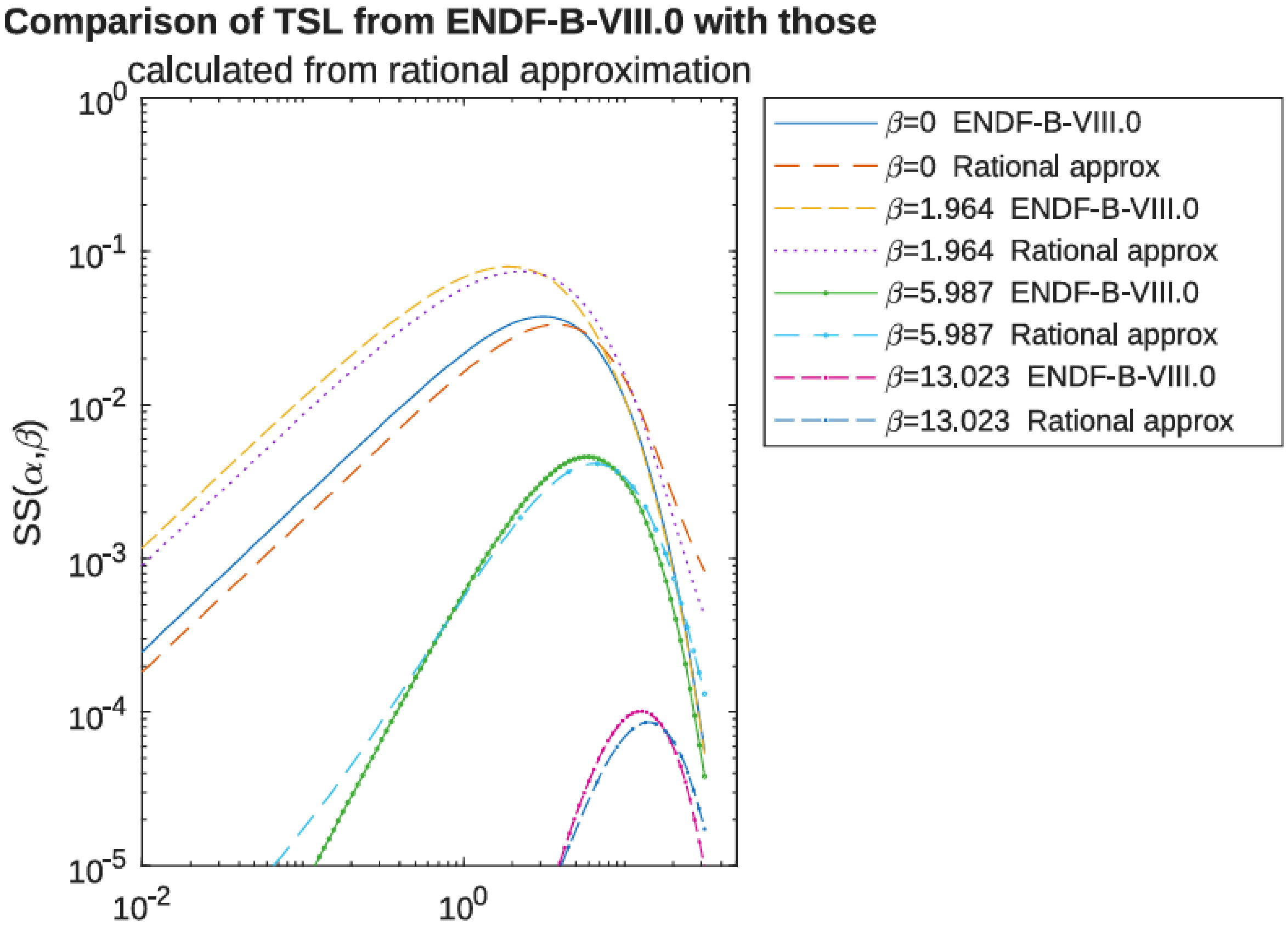

**Fig.2a. Comparison of Symmetric TSL calculated with 20 terms in the analytic series with the values given in ENDF-B-VIII.0 for Be-metal**

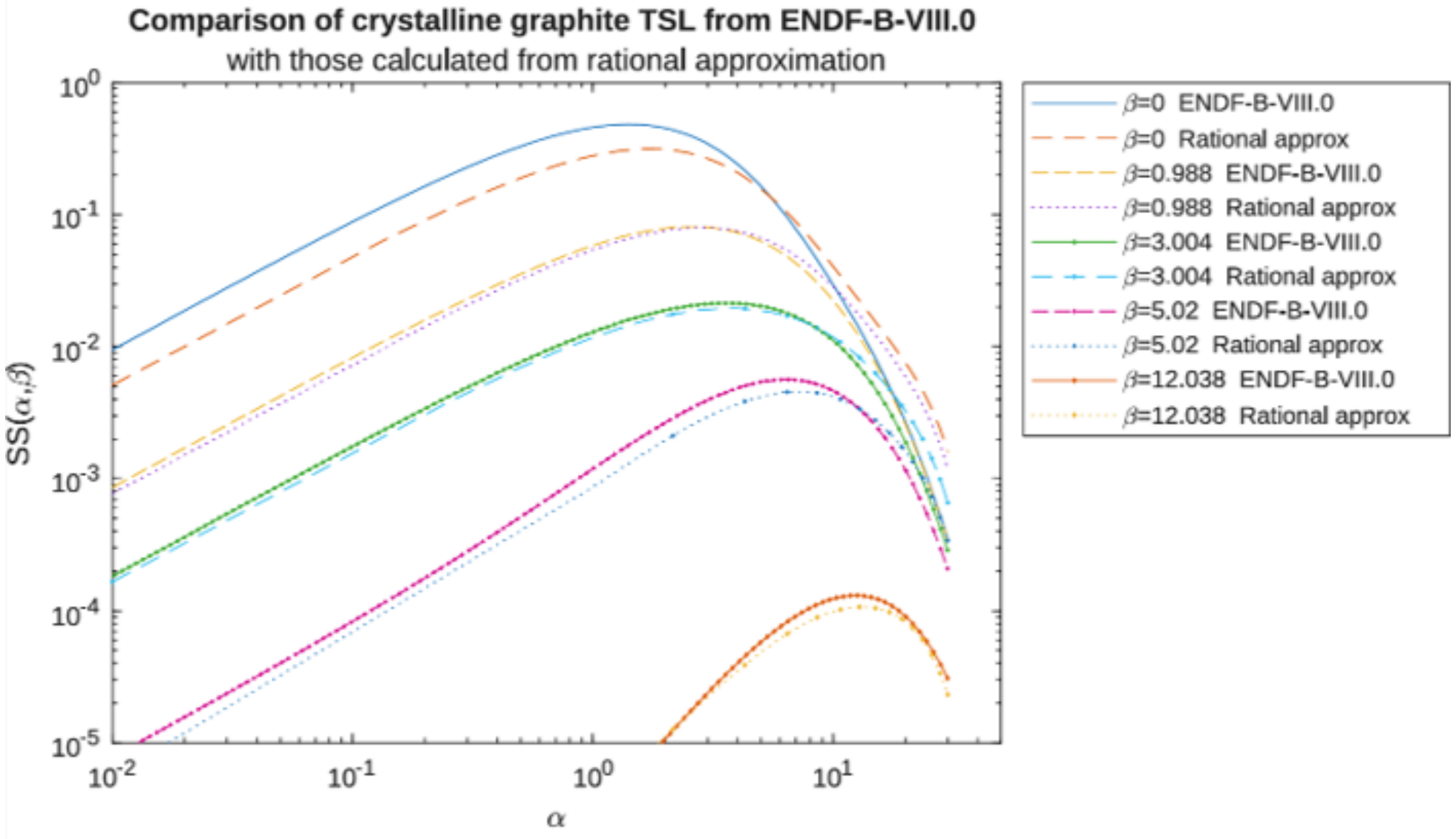

**Fig.2b. Comparison of Symmetric TSL calculated with 20 terms in the analytic series with the values given in ENDF-B-VIII.0 for crystalline graphite**

As earlier, the agreement with rational form approximated TSL values with the values given in ENDF-B-VIII.0 is good even for higher β values.

### *2.3 Convergence of the series and upper bound of the remainder terms*

Convergence of the symmetric TSL series (8) (without the multiplying factor $\frac{e^{\beta/2}e^{-\propto\lambda}}{2\pi}$ ) by SMA was shown (Keshavamurthy et.al., 2024) by a convergent comparison series. The focus was only on convergence and not on the remainder. After performing some algebra, we have now obtained a closed form bound (RHS) for the remainder after *r-1* terms to be

$$\mathcal{R}(\alpha,\beta,r) \equiv \sum_{n=r}^{\infty} S(\alpha,\beta,n) < \sum_{n=r}^{\infty} \frac{(2\pi)^{n/2}\alpha^n}{n!} 2R_{max}^n \frac{nd_{max}+\beta+nc_{max}}{n^2c_{min}^2}\, p^n$$

$$= \frac{2\Lambda^r p^r}{r!\, c_{mn}^2}\left\{\frac{d_{max}+c_{max}}{r}\ {}_2F_2(1,r;r+1,r+1;\Lambda p) + \frac{\beta}{r^2}\ {}_3F_3\,(1,r,r;r+1,r+1;\Lambda p)\right\}$$

…..(22)

where $R_{max}$ ,$d_{max}$ , $c_{max}$ are maximum of $R_i$, $d_i$ ,$c_i$ and $c_{min}$ is minimum of $c_i$ in the range *i=1,2..p.* $\Lambda = \sqrt{2\pi}\,\alpha R_{max}$ . It may be mentioned here that there was an inadvertent omission of the term $p^n$ in our earlier paper. This expression is not very useful in practice as it gives a bound far greater than the actual value of the remainder as we will see in the next section.

#### *2.3.1 Upper Bound by reduced TSL series*

We use another comparison series to show the convergence of the TSL series reduced by application of combinatorics and get an upper bound for the remainder. The upper bound has again a closed form expression given by

$$\mathcal{R}(\alpha,\beta,r) \equiv \sum_{n=r}^{\infty} S(\alpha,\beta,n) < \sum_{n=r}^{\infty} \frac{(2\pi)^{n/2}\alpha^n}{n!} 2R_{max}^n \frac{nd_{max}+\beta+nc_{max}}{n^2 c_{min}^2} \, C(n+p-1,p-1) \quad (23)$$

$$= \frac{2\Lambda^r C(r+p-1,p-1)}{r!\; c_{mn}^2} \{ \frac{d_{max}+c_{max}}{r} \, {}_3F_3(1,r,r+p;r+1,r+1,r+1;\Lambda)$$

$$+ \frac{\beta}{r^2} \; {}_4F_4\,(1,r,r,r+p;r+1,r+1,r+1,r+1;\Lambda)\} \equiv \mathcal{R}^b(\propto,\beta,r) \quad (24)$$

where $C(r+p-1,p-1) = \frac{(r+p-1)!}{r!p!}$ is the total number of unique permutations of all the partitions of $r$. This number is much smaller than $p^r$. For Be with $p$=9, the ratio of number of $p^n$ to C(n+p-1,p-1) is as high as 3345 if $r$=8 and $3.9 \times 10^{12}$ if $r$=20. For Graphite with $p$=17, the ratio is 9485 if $r$=8 and $5.56 \times 10^{14}$ if $r$=20. The comparison series sum is actually an upper bound for the remainder which we denote by $\mathcal{R}^b(\propto,\beta,r)$. Hypergeometric functions given above are easily calculated by inbuilt software routines almost instantly. Let us define the remainder of $r$ terms, $\sum_{n=r}^{\infty} S(\alpha,\beta,n)$ by $\mathcal{R}(\alpha,\beta,r)$ and sum of the series up to $r$-1 terms by $S_{r-1}(\propto,\beta)$. The absolute relative error is then given by

$$\epsilon_{rel}(\alpha,\beta,r) = \frac{\mathcal{R}(\alpha,\beta,r)}{S_{r-1}(\alpha,\beta)+\mathcal{R}(\alpha,\beta,r)} \quad (25)$$

While the absolute relative error is difficult to evaluate, we can get upper bounds for the relative error by using (24). Since $S_{r-1}(\alpha,\beta)$ and $\mathcal{R}(\alpha,\beta,r)$ are positive, an upper bound of the relative error denoted by $\epsilon_{rel}^b(\alpha,\beta,r)$ is given by

$$\epsilon_{rel}^b(\alpha,\beta,r) = \frac{\mathcal{R}^b(\alpha,\beta,r)}{S_{r-1}(\alpha,\beta)} > \epsilon_{rel}(\alpha,\beta,r) = \frac{\mathcal{R}(\alpha,\beta,r)}{S_{r-1}(\alpha,\beta)+\mathcal{R}(\alpha,\beta,r)} \quad (26)$$

The goodness of approximation of the series by finite number of terms is estimated by upper bounds of the remainder term of the series. Thus (26) gives us an upper bound for the relative error. Expression (26) is a general one and can be applied to any material in any (α, β) region provided the Phonon Density of States of the material is represented in a rational form given in (4).

We have given the relative error bounds in the rational form representation for the 4 example cases of Be and Graphite, two from ENDF-B-VII and two from ENDF-B-VIII.0 in the Figs.3-4. Along with them, we have given the values of symmetric TSL SS (α, β) computed taking up to 20 terms in the analytic series.

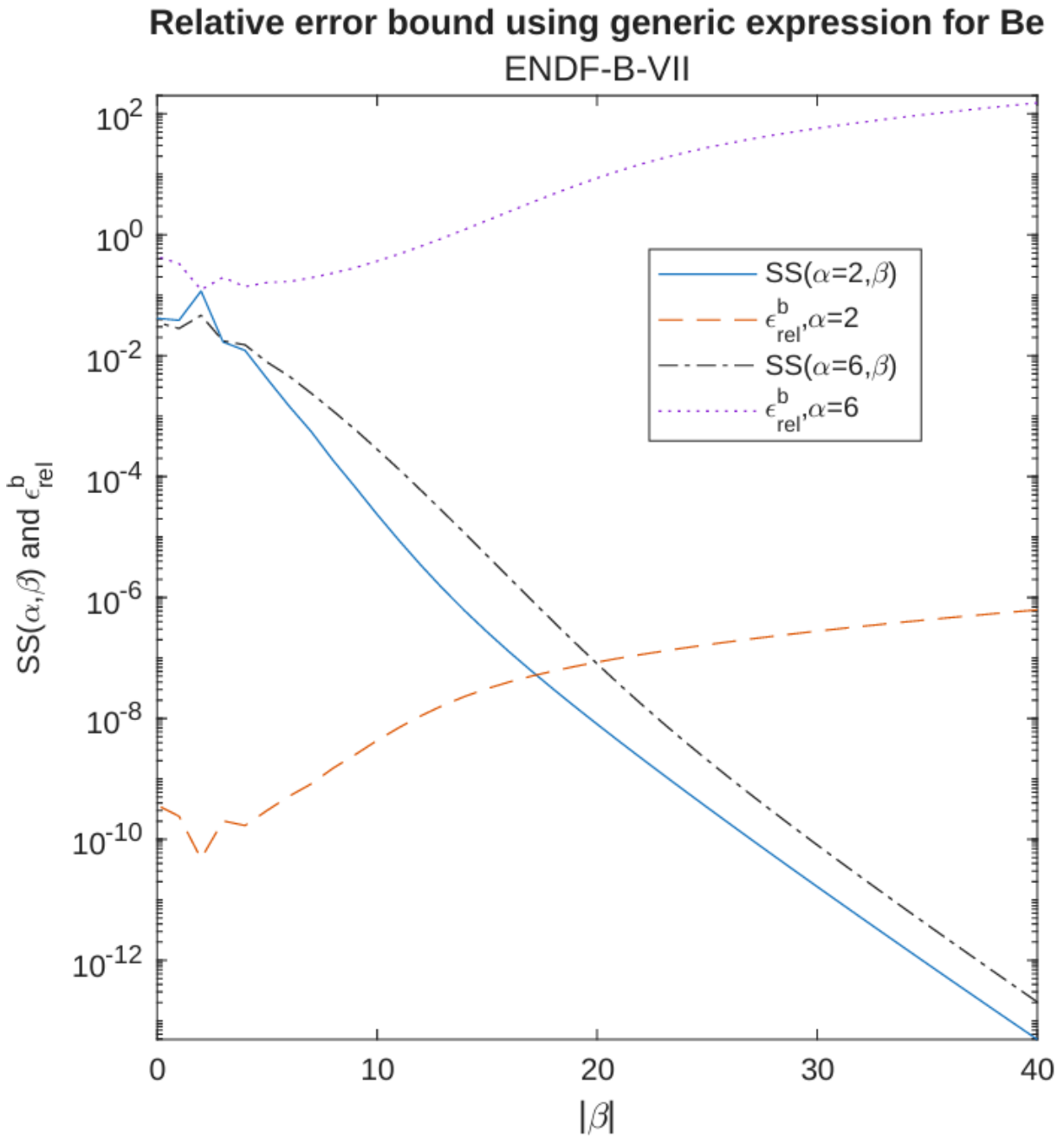

Fig.3a

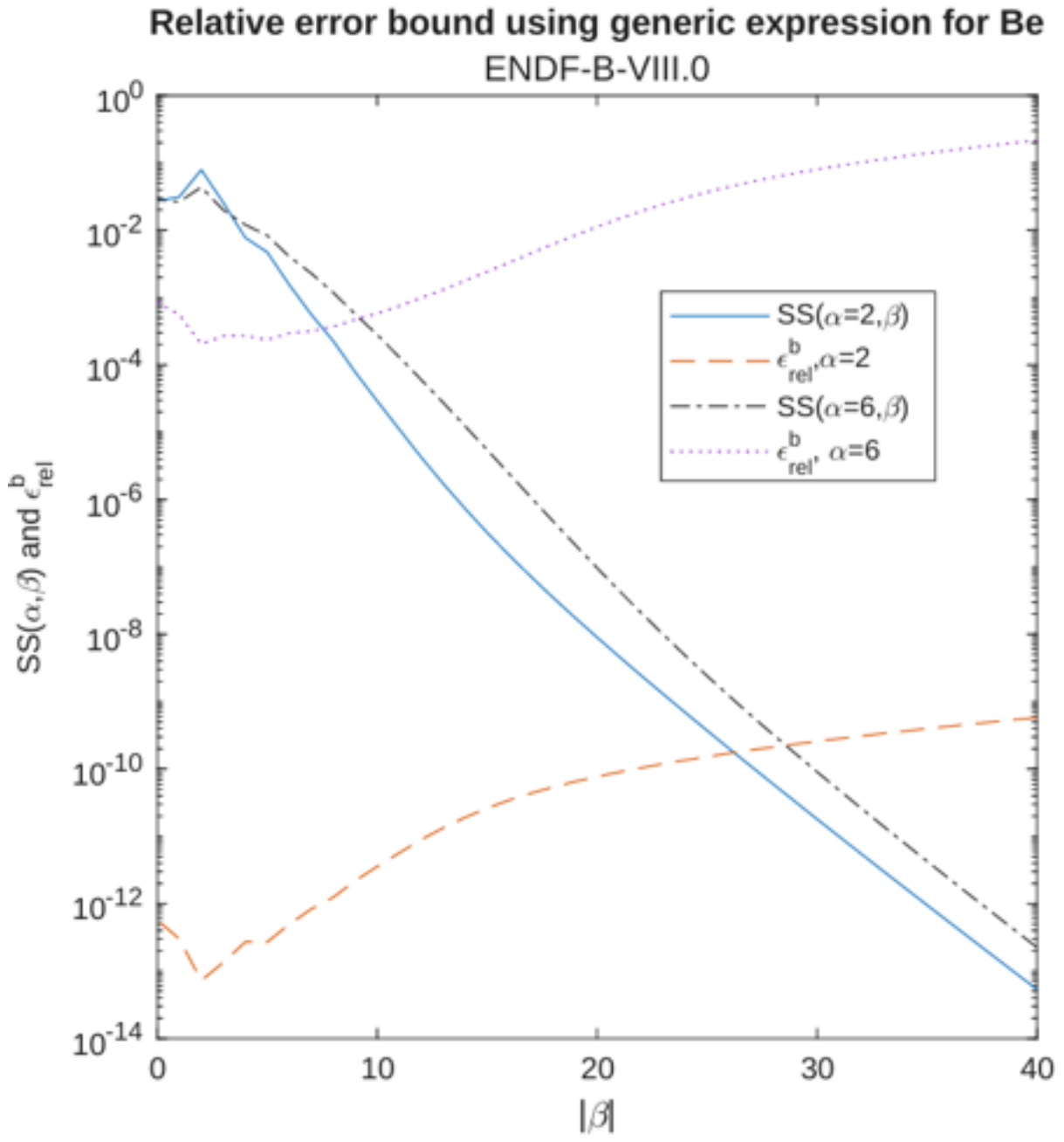

Fig. 3b

**Fig.3 Relative upper bound error $\boldsymbol{\epsilon^b_{rel}(\alpha, \beta, 21)}$ for Be estimated from the general expression (26) from the analytical series approximated for ENDF-B-VII and ENDF-B-VIII.0.**

This bound can be useful for low α values. But for higher α values, relative error bounds are sometimes too high, especially for materials like graphite with more complex shapes of PDOS if the number of terms is restricted to 20.

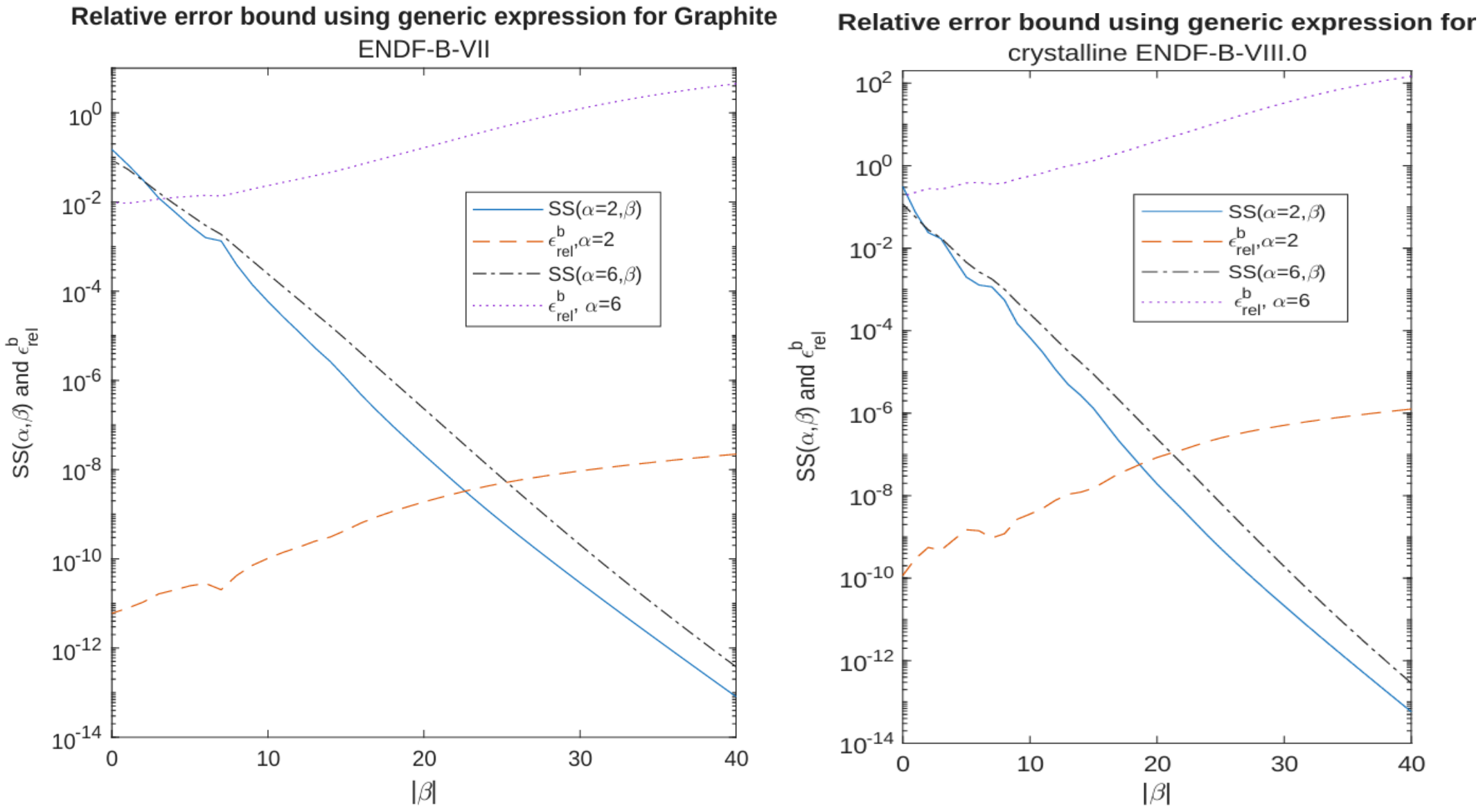

**Fig.4 Relative upper bound error $\boldsymbol{\epsilon^b_{rel}(\alpha, \beta, 21)}$ for Graphite estimated from the general expression, (26) from the analytical series approximated for ENDF-B-VII and ENDF-B-VIII.0.**

### *2.4 A more restrictive upper bound of the remainder of TSL*

Let us assume that ratios of succeeding terms of the series become a decreasing sequence after $r$-1 terms for an (α,β) pair. Then this can give us a more restrictive relative error bound. We take the ratio of the actual computed $r^{th}$ term to $(r\text{-}1)^{th}$ term. The behavior of the ratio of

$\tau_n = S(\propto, \beta, n)/S(\propto, \beta, n-1)$ as n→∞ can be understood by a tractable upper bound for the ratio $\tau_n$. It can be obtained by working out by using the upper bound (23) of for $S(\propto, \beta, n)$ and a lower bound $S(\propto, \beta, n-1)$ by using the well known general inequality, $a \sin(x) + b\cos(x) > -\sqrt{a^2 + b^2}$ in (20). An upper bound of $\tau_n$ as n→∞ can be obtained by working out $Lim_{n\to\infty} \frac{Max\,(S(\propto,\beta,n)}{Min(S(\propto,\beta,n-1))}$ . It is found easily that it is inversely proportional to n when n is large. Hence the sequence $\{\tau_n\}_{n=r}^{\infty}$ will be a decreasing one starting from some value *r*. Higher values of *r* would be required for higher values of momentum transfer, α. The restricted upper bound $\mathcal{R}^{rb}$ of the remainder is then obtained by a standard simple argument to be

$$\mathcal{R}^{rb} = \frac{S(\propto,\beta,r)}{(1-\tau_r)} \tag{27}$$

### *2.4.1 Example cases*

We have considered again the four cases of Be and Graphite taking PDOS from ENDF-B-VII and from ENDF-B-VIII.0. We have estimated the more restrictive relative error bound $\epsilon_{rel}^{rb}(\alpha, \beta, r)$ by using the above upper bound $\mathcal{R}^{rb}$ in (26). Please note that expression (27) cannot be used if the ratio $\tau_r$ is greater than 1.

For purposes of illustration, we have considered 20-term approximation of the series. The relative bounds are plotted as a function of energy transfer for one low value of alpha and another for high value of alpha to depict the trends along with their 20-term approximated values. The remainder bound calculated is actually for terms starting from r=20, since it requires the value of the $20^{th}$ term. The 20-term values are also plotted

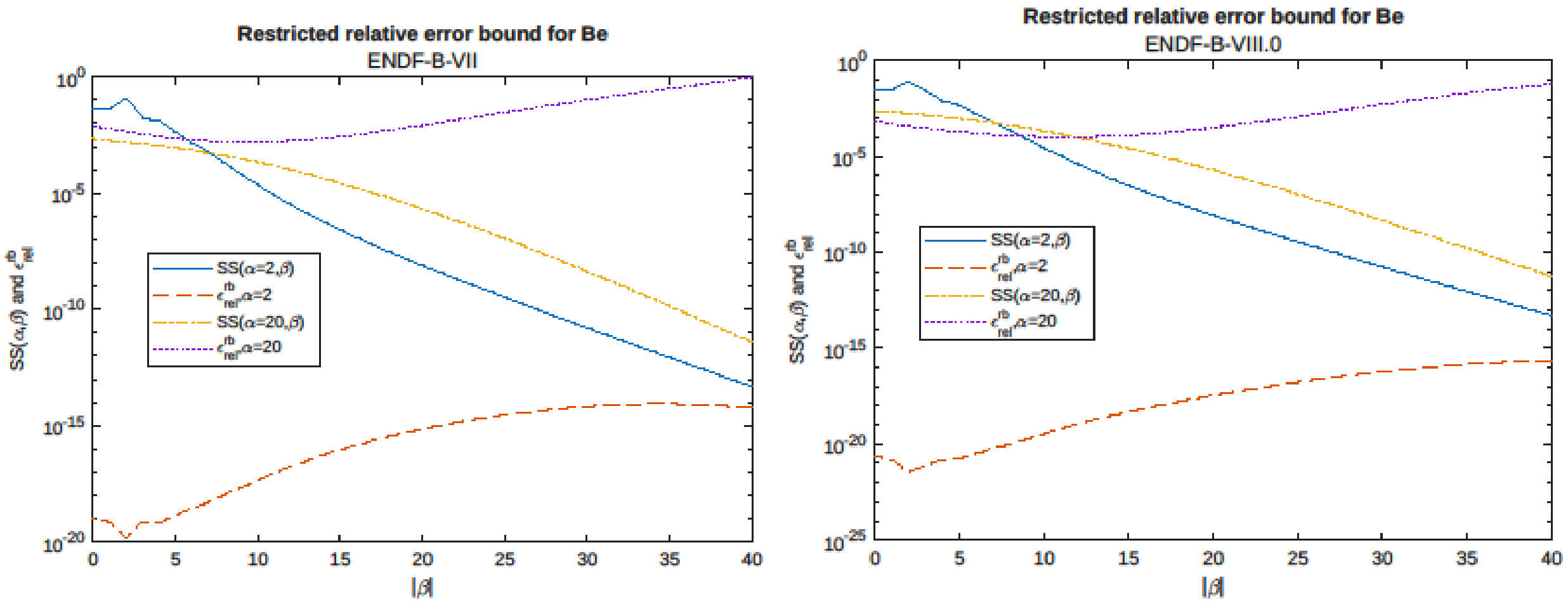

**Fig.5. The more restrictive relative error bounds $\epsilon_{rel}^{b}(\alpha, \beta, 20)$ from the expression (27) for Be metal. The relative error bounds are much lower than the bounds (Fig.3) from the generic expression (24).**

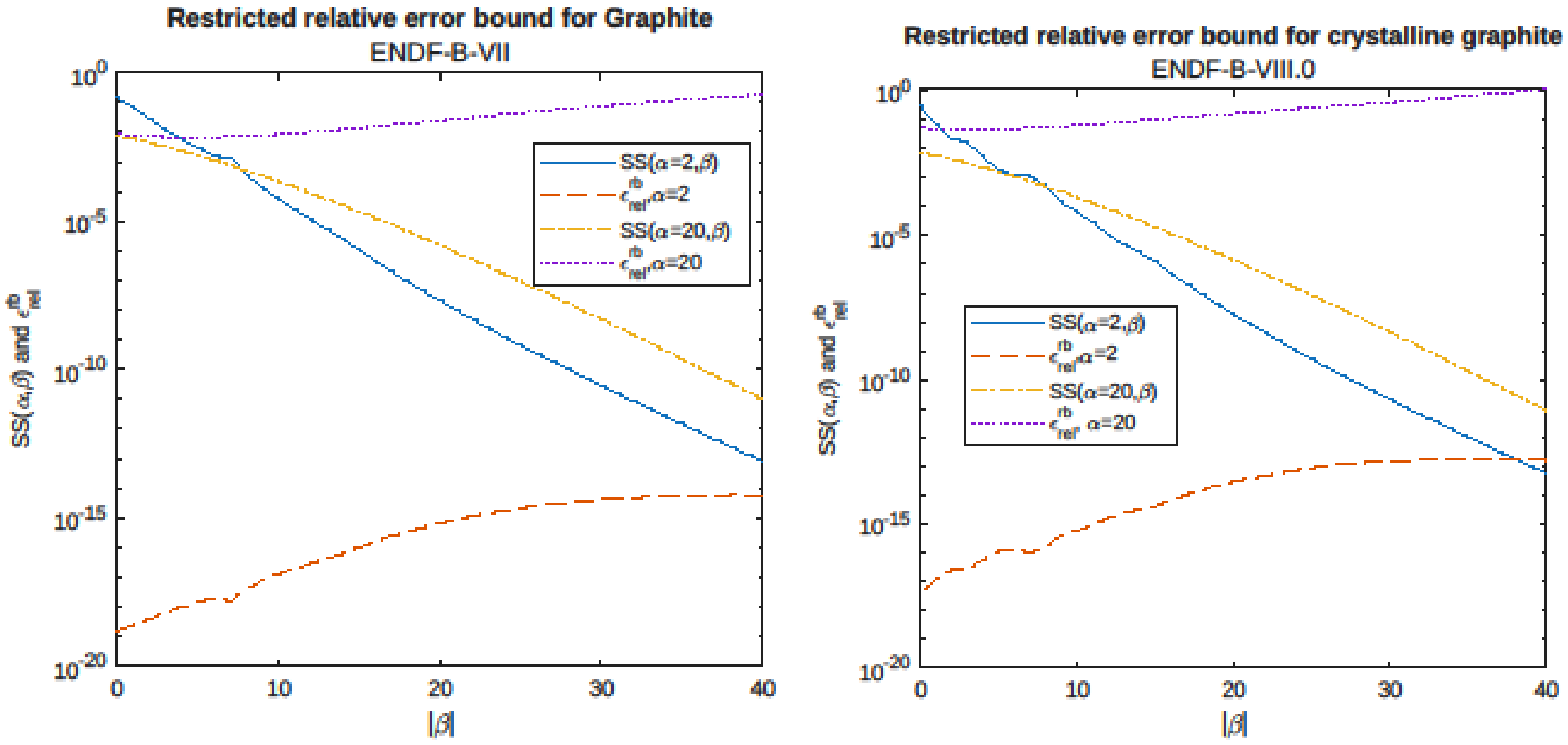

**Fig.6. The more restrictive relative error bounds $\epsilon_{rel}^{rb}(\alpha, \beta, 20)$ from the expression (27) for crystalline graphite. They are much lower than the bounds (Fig.4) from the generic expression (24)**

One may notice that bounds of relative error show for Be metal, 20 term approximation works with good accuracy up to α value of 20. Beyond this value the number of terms in the series needs to be much higher. Also for high values of α, the sequence of terms do not show a decreasing trend if the number of terms is not sufficiently high and hence the bound (27) cannot be used. For Graphite with as many as 8 peaks, the relative error bounds for the 20-term series are still good for low values of α for all values of β. The bound increases rapidly beyond for higher values of α even for relatively values of β as low as 10. Therefore this indicates that there is need to go for higher number of terms in the series for higher values of α. This is in conformity with experience with LEAPR use. However, actual values of TSL are much lower when the relative error bounds are high.

## 3.0 Functional properties of terms of the series

In simulations, thermal neutron scattering data are often prepared as large look-up high memory multi-dimensional tables or alternatively cumulative distribution functions (CDFs) can be constructed in both momentum transfer α and energy exchange β to reduce the memory requirement burden (Pavlou, Ji and Forrest, 2016). A more advanced method of phonon sampling was developed by (Trainer and Forget, 2023) which reduces the memory burden. Some more improvements are discussed in (Gavin Ridley and Forget, 2025)

This section discusses properties that may prove useful from the perspective of fast calculations. As discussed in the earlier section, higher values of α require higher number of terms. Computation of the higher terms can become computationally expensive even in our approach. This section looks for properties of terms that may be useful for extrapolations and interpolations. We express each term of the series into a momentum transfer dependent and an energy transfer dependent part,

$$S(\propto, \beta, n) = \frac{(2\pi)^{n/2} e^{-\lambda\alpha} \alpha^n}{n!} \Omega(\beta, n) \tag{28}$$

Here $\Omega(\beta, n)$ is momentum transfer independent and given by

$$\Omega(\beta, n) = \sum_{N=1}^{T_n} X_N \frac{(\delta_N + \beta)\xi_N + \kappa_N \chi_N}{(\delta_N + \beta)^2 + {\kappa_N}^2} \tag{29}$$

The symbols on RHS are explained in (21).

For the four examples that we have discussed in the previous section, we have plotted $\Omega(\beta, n)$ as a function of *n* in the Figs.7-8. One may see that the observed behavior is remarkable in the sense that it becomes exponentially decreasing and hence linear on logarithmic scale beyond a certain *n* value in all the four examples for all values of β.

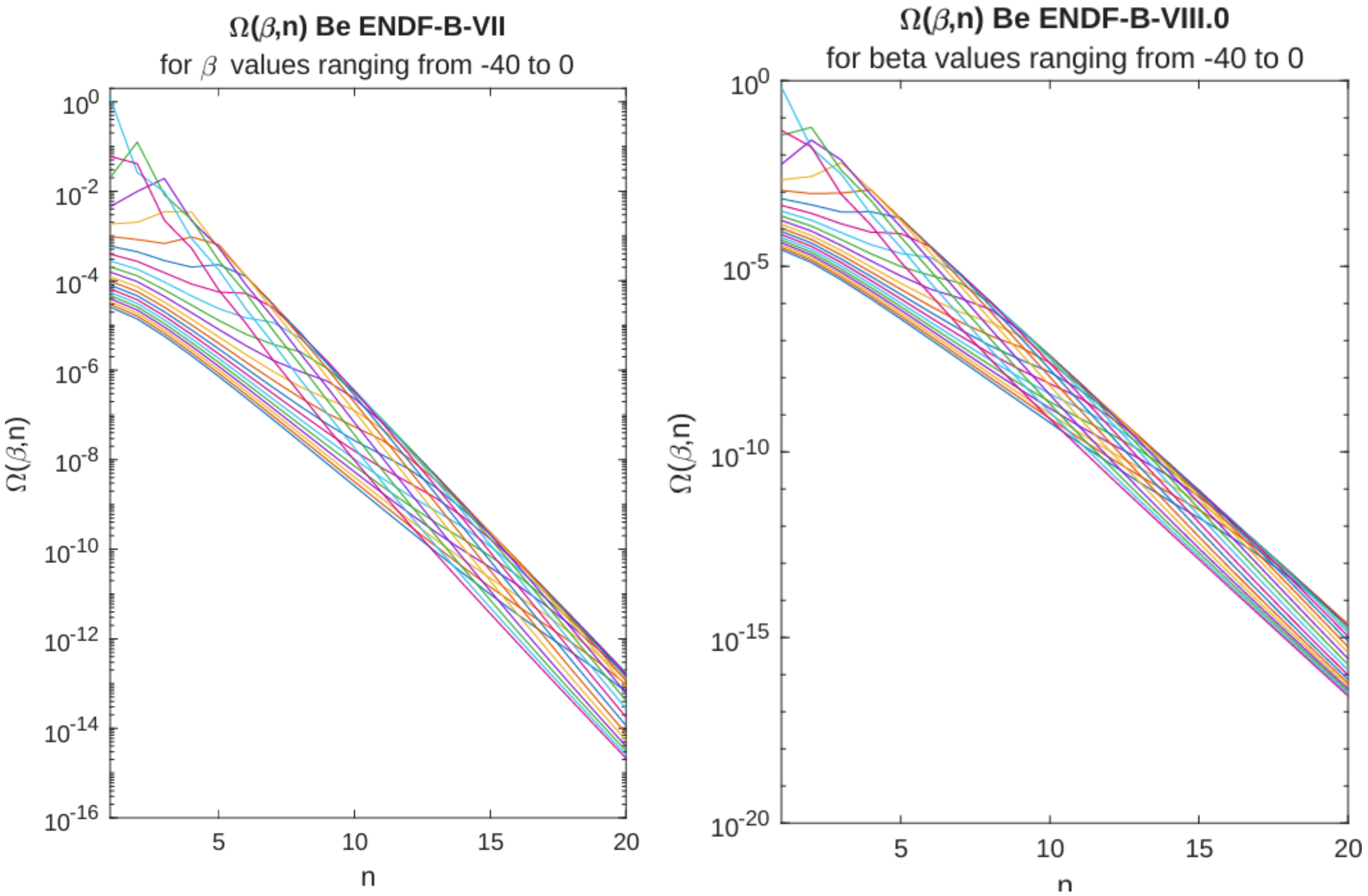

**Fig 7. The behavior of the α (momentum transfer) independent part Ω(β,n) for Be metal as the term order n increases. It becomes exponentially decreasing as n becomes large in both the cases. Values of β change in steps of 2, lowest curve corresponding to β=-40.**

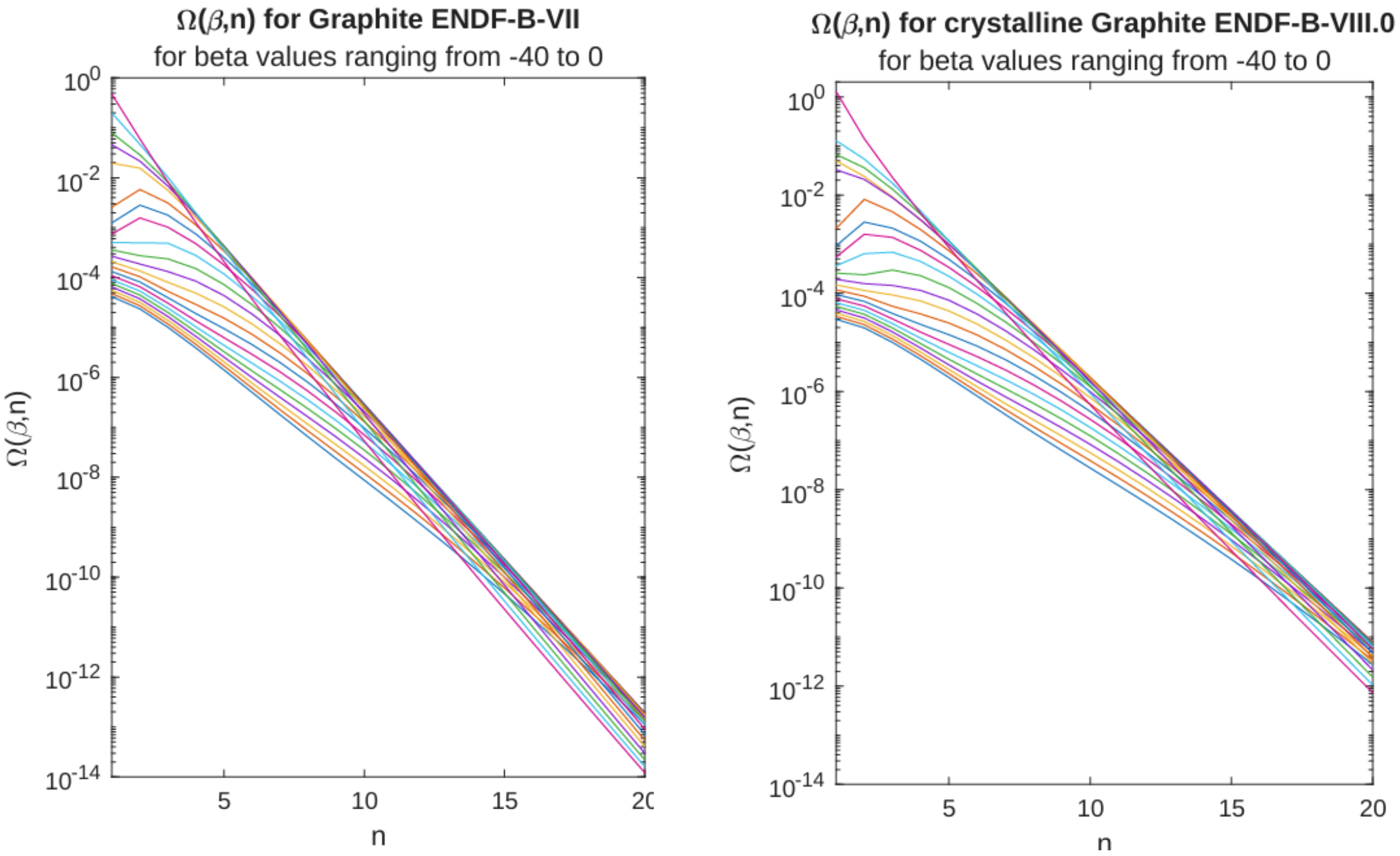

**Fig 8. The behavior of the α (momentum transfer) independent part Ω (β,n) for Graphite as the term order n increases. It becomes exponentially decreasing as n becomes large in both the cases. Values of β change in steps of 2, lowest curve corresponding to β=-40.**

This is observed for all cases particularly for higher values of *n*. The decreasing behavior of $\Omega(\beta, n)$ also means the sequence of $S(\propto, \beta, n)$ starts decreasing after a certain value of *n*. This paves the way for using the more utilitarian restrictive bound (27). This behavior of $\Omega(\beta, n)$ also makes it amenable to easy extrapolations in *n*.

Behavior of terms $\Omega(\beta, n)$ as a function of β is also depicted in Figs. 9 and 10. For high order terms, the behavior has simple shapes. A finer grid of β (energy transfer), if needed, would not entail large memories to make it amenable for easy interpolations.

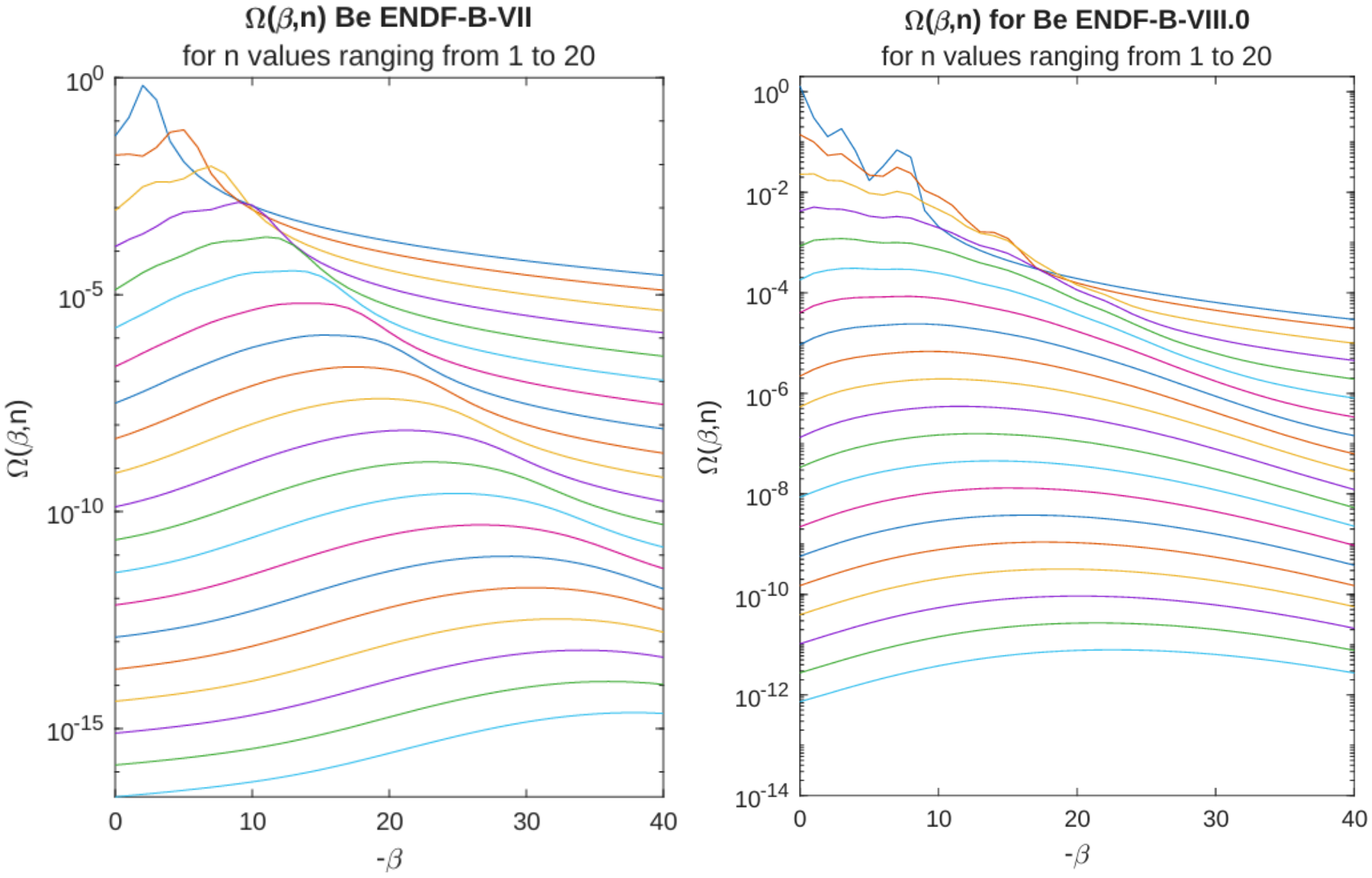

**Fig.9: The behavior of the α (momentum transfer) independent part Ω(β,n) for Be metal as a function of β. It has simple shapes for higher order terms. Lowest curve corresponds to n=20.**

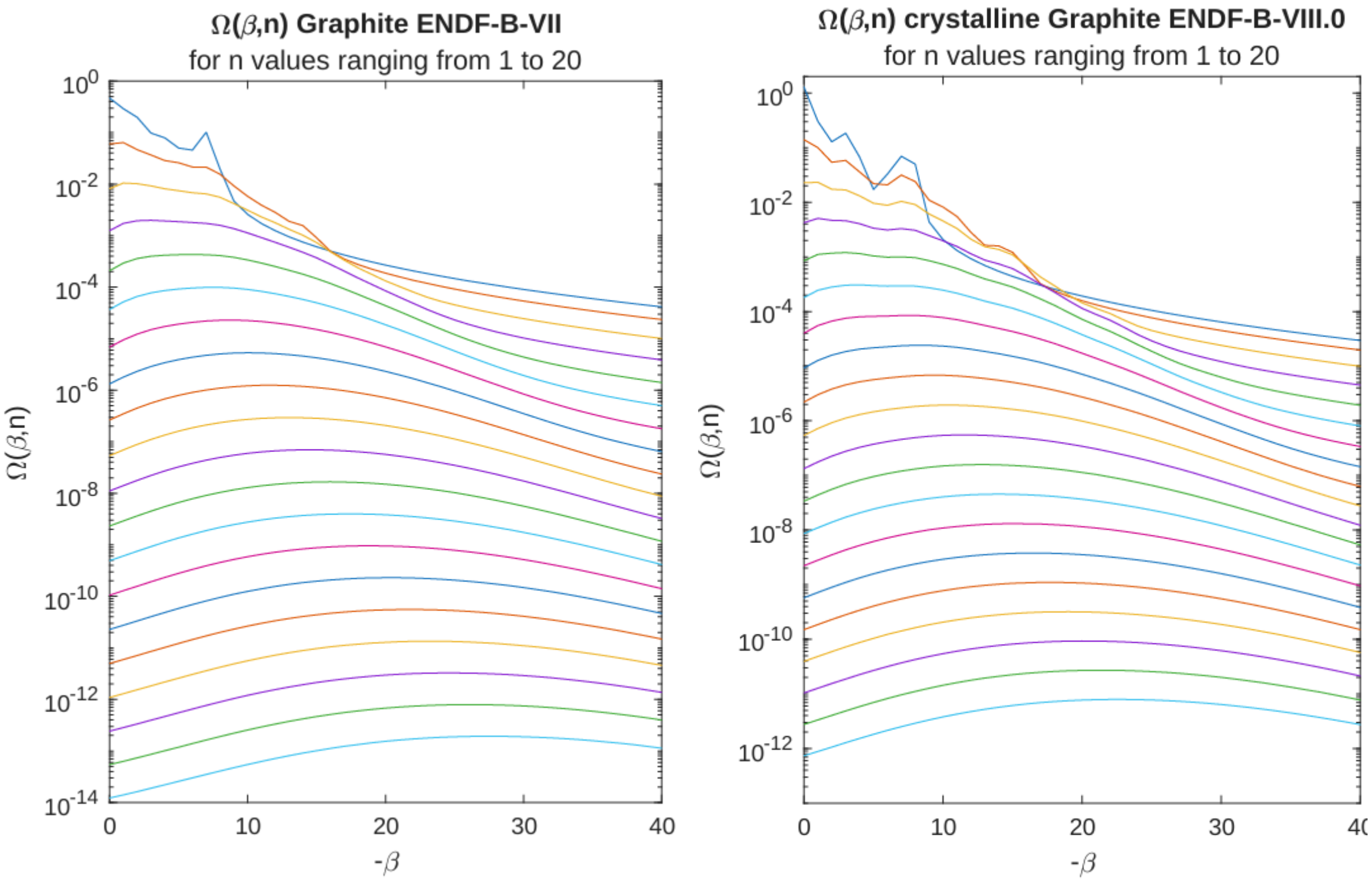

**Fig.10: The behavior of the α (momentum transfer) independent part Ω (β,n) for Graphite as a function of β. It has simple shapes for higher order terms. Lowest curve corresponds to n=20.**

Table of $\Omega(\beta, n)$ for sufficiently high (β, *n*) would make computation of $S(\propto, \beta)$ becomes trivial and fast. The memory requirements would be low since the behaviors are smooth and a coarse grid of (β, *n*) can be chosen depending on the accuracy requirements.

## 4.0 Conclusions

We have investigated convergence and utilitarian properties of the analytic series for neutron Thermal Neutron Scattering. This work has shown that the phonon expansion converted to an analytic series is amenable to computation of remainder term. The series allowed us to obtain closed forms for remainder term for the phonon expansion series, first time to our knowledge. This adds great value in practical computations. In addition to the generic bound, we have found a way of finding a more utilitarian restrictive bound if the terms show a decreasing trend, which is bound to happen for some value of $n$ if the values of $\Omega(\beta, n)$ is a decreasing sequence in $n$. In practical cases this proves to be a great advantage to get the accuracy of terminating the series for a given number of terms used in the series. All the estimation of relative errors assume that experimental or theoretical model PDOS data can be expressed in rational forms.

We have illustrated the calculation of remainder terms for two sets of PDOS and TSL data of Be and graphite chosen from ENDF-B-VII and ENDF-B-VIII.0.

Our further phenomenological analyses of the example cases show that the behavior of $\alpha$ (momentum transfer) independent terms $\Omega(\beta, n)$ as functions of order $n$ for any energy transfer is mostly linear for higher order terms. The smooth behavior of higher order terms as functions of energy transfer makes it amenable to coarse grid interpolation. Prepared tables of $\Omega(\beta, n)$ would make the computation of TSL at any value of $(\alpha, \beta)$ very fast. For lower order terms whose actual values are higher, direct use of our analytical series can also be very fast. Based on the four example studies with very different shapes of PDOS, we expect the properties to hold for most of the materials

The present study strengthens the case of using rational forms for PDOS for materials as the method converts phonon expansion series into an analytic series which have good utilitarian properties.